\documentclass[11pt]{article}

\usepackage[preprint]{acl}

\usepackage{times}
\usepackage{latexsym}
\usepackage[T1]{fontenc}
\usepackage[utf8]{inputenc}
\usepackage{microtype}
\usepackage{inconsolata}
\usepackage{graphicx}
\usepackage{amsmath}
\usepackage{amssymb}
\usepackage{booktabs}
\usepackage{listings}
\usepackage{tcolorbox}
\tcbuselibrary{breakable}

\title{Rethinking Visual Document Retrieval with Agentic Search \\using Learned Sparse Representations}

\author{
  \textbf{Tz-Huan Hsu}\quad
  \textbf{Jimmy Lin} \\[3pt]
   David R. Cheriton School of Computer Science \\
    University of Waterloo
  \qquad
}

\begin{document}
\maketitle

\begin{abstract}

Visual document retrieval is dominated by dense retrievers that map textual queries and page images into a shared embedding space for semantic matching.
While learned sparse retrievers may offer greater search efficiency and require less storage than their dense counterparts, a substantial gap in one-shot retrieval effectiveness remains.
Motivated by prior findings that more capable agents can narrow the effectiveness gap between lexical and dense retrieval in textual agentic search, we ask: \textit{Is learned sparse retrieval with inverted indexes sufficient for agentic search over visual documents?}
We extend Piika, a BM25-based search agent for text, to retrieve page images from an inverted index of learned sparse representations and to crop them for fine-grained inspection.
We show that Piika with GPT-6.1-Terra and V-SPLADE-Efficient is competitive with strong one-shot dense baselines on ViDoRe v1 and surpasses them on the more challenging ViDoRe v2 and out-of-distribution query sets.
Piika achieves its largest gains over one-shot V-SPLADE-Efficient on sets containing non-English queries, where the effectiveness gap between sparse and dense retrieval is widest.
Overall, our results suggest that learned sparse retrieval with inverted indexes is sufficient for effective agentic search over visual documents.

\end{abstract}

\section{Introduction}

Visual document retrieval aims to identify page images relevant to a given textual query.
Dense retrieval, the predominant approach to this task, maps textual queries and page images into a shared embedding space to support semantic matching across modalities~\cite{dse,colpali,mmebed,vlm2vec,gme}.
By encoding page images directly, dense retrievers simplify corpus preparation by eliminating the need for optical character recognition (OCR) or caption generation.
Although dense retrievers are effective, indexing and searching dense representations can incur substantial computational and storage costs as the corpus grows.

Recent advances in multimodal learned sparse retrieval~\cite{mmlsr,vsplade} offer an alternative.
By directly encoding textual queries and page images as sparse vectors over a shared vocabulary, learned sparse retrievers support efficient search through inverted indexes, potentially reducing computational and storage costs.
However, a substantial effectiveness gap can remain between learned sparse and dense retrievers in one-shot visual document retrieval.
This effectiveness gap favors the adoption of dense retrieval despite its additional resource requirements.

The emergence of agentic search invites a reconsideration of this trade-off.
Prior work~\cite{piika} on textual agentic search suggests that as agents become more capable, the effectiveness gap between lexical and dense retrieval can narrow.
Applying the same lexical approach to visual documents, however, would require additional preprocessing to extract searchable text from page images.
Learned sparse retrieval allows us to retain the use of inverted indexes while encoding page images directly.
We hypothesize that pairing a learned sparse retriever with a capable vision-language agent can narrow the effectiveness gap with one-shot dense retrievers.
We therefore ask: \textit{Is learned sparse retrieval with inverted indexes sufficient for agentic search over visual documents?}

We address this question by extending Piika~\cite{piika}, a BM25-based search agent designed for text, to visual document retrieval.
We replace BM25 with V-SPLADE~\cite{vsplade}, a learned sparse retriever for visual documents, using Pyserini~\cite{pyserini} as the inverted-index search backend. We also replace the original \texttt{read\_document} tool with \texttt{zoom}, which allows the agent to inspect fine-grained visual details.

We evaluate Piika across 16 visual document retrieval sets from MMEB-V2~\cite{vlm2vec}, using two variants of V-SPLADE and five dense retrievers based on vision-language models (VLMs) as one-shot retrieval baselines.
On ViDoRe v1~\cite{colpali}, one-shot V-SPLADE-Efficient~\cite{vsplade} achieves nDCG@5 of 67.0, trailing the strongest dense baseline by 22.6 points.
With GPT-6.1-Terra guiding the search, Piika raises this score to 87.1 and narrows the gap to just 2.5 points.
Piika surpasses all five dense baselines on each of the four ViDoRe v2~\cite{vodorev2} query sets and both out-of-distribution  (OOD) sets, averaging 75.9 and 83.6, respectively.

We observe the largest gains on the five query sets containing non-English queries, where one-shot V-SPLADE-Efficient exhibits the widest effectiveness gaps relative to dense retrieval.
Across the two French-language sets in ViDoRe v1 and the three multilingual sets in ViDoRe v2, Piika with GPT-6.1-Terra raises mean nDCG@5 from 28.4 to 78.8, a gain of 50.4 points.

Overall, our results echo prior findings on lexical retrieval in textual agentic search~\cite{piika} and suggest that learned sparse retrieval with inverted indexes is sufficient for agentic search over visual documents. Our contributions are as follows:
\begin{itemize}
    \item We extend Piika to search an inverted index of learned sparse image representations and inspect selected regions of retrieved images.
    \item We show that Piika with GPT-6.1-Terra narrows the gap between learned sparse and VLM-based dense retrieval on ViDoRe v1 and surpasses one-shot dense baselines on the more challenging ViDoRe v2 and OOD sets.
    \item We find that Piika achieves its largest gains over one-shot V-SPLADE-Efficient on the five query sets containing non-English queries.
\end{itemize}

\section{Related Work}
\subsection{Visual Document Retrieval}

Converting page images into text through OCR or caption generation enables retrieval with BM25~\cite{bm25} or dense text retrievers~\cite{dense,qwen-embedding}.
However, this preprocessing can substantially reduce document encoding throughput.

Multimodal dense retrievers~\cite{dse,gme,vlm2vec,qwen-vl-embedding} bypass this step by mapping textual queries and page images directly into a shared embedding space.
Multi-vector retrievers such as ColPali~\cite{colpali} use late interaction~\cite{colbertv2} for finer-grained matching.
Despite their strong retrieval effectiveness, dense retrievers can require substantial memory and storage at scale, especially when using auxiliary indexes such as HNSW graphs~\cite{hnsw,operational-advice}.

Extending learned sparse retrieval for text~\cite{splade,sparseup}, multimodal sparse retrievers~\cite{mmlsr,vsplade} encode queries and images as sparse vectors over a shared vocabulary.
These representations support inverted indexing, potentially reducing memory and storage requirements.
However, learned sparse retrievers can still trail strong dense baselines in one-shot retrieval effectiveness~\cite{vsplade}.

\subsection{Agentic Search}

Retrieval-augmented generation~\cite{rag} grounds model responses in retrieved evidence.
Agentic search~\cite{search-o1,search-r1} extends this approach by allowing large language models to refine their queries based on earlier results, often interleaving reasoning, tool use, and observation as in ReAct~\cite{react}.
Multimodal search agents~\cite{vidorag,reflect-and-retrieve} use vision-language models to inspect retrieved images and issue follow-up queries when the available evidence is insufficient.

Direct Corpus Interaction~\cite{dci} allows agents to bypass a dedicated retriever and search a corpus directly through code or shell commands.
To address the scalability challenges of direct corpus interaction on large corpora, Dr-DCI~\cite{drdci} uses a retriever to populate a local workspace that the agent can search directly.
However, both approaches rely on tools such as \texttt{grep} and thus require additional preprocessing to extract searchable text from page images.

For indexed search, reasoning-aware retrievers such as AgentIR~\cite{agentir} incorporate the agent's reasoning trace alongside its query to better capture search intent.
Work on Piika~\cite{piika} examines how the agent's own capabilities affect the choice of retriever, showing that stronger agents can narrow the effectiveness gap between BM25 and dense retrieval in textual search.
Motivated by these findings, we investigate whether inverted indexes can also support effective agentic search over visual documents.

\section{Piika for Visual Document Retrieval}

Piika~\cite{piika} is a lexical search agent built on Pi, a lightweight agent harness.
It replaces Pi's default system prompts and built-in tools with custom prompts and tools designed for textual search.
In this work, we extend Piika to visual document retrieval by retaining its iterative search workflow while adapting its tool interface to retrieve and inspect page images.
Across our experiments with Piika, we hold the agent harness, retriever, tool interface, and inference budgets fixed while varying the VLM backbone.

Given a textual query $q$ and a corpus $\mathcal{C}$ of page images, the extended Piika iteratively searches $\mathcal{C}$ to produce a ranked list.
At each step $t$, the agent uses $q$ and previous tool outputs to decide whether to invoke tools for more context or to submit its final ranking $R_{\mathrm{final}}$.

We retain Piika's hard and soft termination policies.
The hard policy terminates the agent's execution when the time budget expires.
Under the soft policy, as the deadline approaches, the harness disables further tool calls and prompts the agent to submit its final ranking based on the accumulated evidence.
To prevent requests from exceeding the VLM’s image input limit, we extend the soft policy to also trigger when a tool call would exceed the image budget. 
Both search previews and zoom crops count toward this budget.

\subsection{Inverted Indexing of Visual Documents}
We use Pyserini~\cite{pyserini} to search Lucene inverted indexes of learned sparse image representations.
At indexing time, V-SPLADE~\cite{vsplade} encodes each page image $d \in \mathcal{C}$ as a sparse vector $\mathbf{w}_d \in \mathbb{R}^{|V|}$ over the token vocabulary $V$.
We quantize each nonzero token weight $w$ into an integer impact using $\max(1, \mathrm{round}(100w))$.
Following the pseudo-document approach~\cite{wacky-weights-learned-sparse}, we encode these quantized weights as term frequencies in Lucene's inverted index.

At query time, V-SPLADE constructs a sparse query vector by looking up learned token weights in a precomputed table, accumulating weights for repeated tokens, and applying the same quantization scheme used for indexing.
Lucene uses the quantized query weights as term-specific boosts and scores each image by computing a query-weighted sum of term frequencies, equivalent to the dot product of the quantized query and image vectors.

\subsection{Tool Interface}
\paragraph{Search.}
As in the original Piika interface, each \texttt{search} call takes a brief rationale, a textual query $q_t$, and an optional argument $k$ specifying the number of results to retrieve.
By default, Piika returns $k=3$ results per search.
Piika submits $q_t$ to Pyserini via its REST API and retrieves the top-$k$ ranking $R_t$. Piika presents the ranking to the agent as a sequence of text and image blocks.
Each result begins with a text block containing its rank, document ID, and retrieval score, followed by an image preview when available.
Piika resizes previews that exceed the VLM's input resolution limits while preserving their aspect ratios.

\paragraph{Zoom.}
Analogous to \texttt{read\_document} in textual search, \texttt{zoom} allows the agent to inspect a selected region of a retrieved image.
The agent provides a brief rationale, the target document ID, and the bounding-box coordinates of the region of interest.
The tool crops the specified region from the full-resolution image and returns it to the agent, enabling inspection of fine-grained visual details that may be obscured in the resized preview.

\providecommand{\tabrowmark}[2]{%
  \expandafter\gdef\csname tabrow@#1\endcsname{#2}%
  \hypertarget{tabrow:#1}{\textup{(#2)}}%
}
\providecommand{\tabrow}[1]{%
  \hyperlink{tabrow:#1}{\textup{(\csname tabrow@#1\endcsname)}}%
}
% ViDoRe v1
\begin{table*}[!t]
\centering
\footnotesize
\setlength{\tabcolsep}{2pt}
\renewcommand{\arraystretch}{1.24}
\vspace{4pt}

\begin{tabular*}{\textwidth}{@{\extracolsep{\fill}}c@{\hspace{0.45em}}l*{11}{c}@{}}
\hline
\noalign{\vskip 2pt}
 & & \multicolumn{11}{c}{\textbf{ViDoRe v1}} \\
\noalign{\vskip 2pt}
\cline{3-13}
\noalign{\vskip 3pt}
 & & \multicolumn{6}{c}{} & \multicolumn{4}{c}{Synthetic DocQA} & \\
\noalign{\vskip 2pt}
\cline{9-12}
\noalign{\vskip 3pt}
 & Method & ArXivQA & DocVQA & InfoVQA & \shortstack{Shift\\Project} & \shortstack{Tab\\FQuAD} & \shortstack{TAT-\\DQA} & AI & Energy & Gov. & Health & \textbf{Avg} \\
\noalign{\vskip 2pt}
\hline
\noalign{\vskip 2pt}
\multicolumn{13}{@{}l@{}}{\textit{One-shot dense retrieval}} \\
\tabrowmark{main:one-shot-vlm2vec-2b}{a} & VLM2Vec-V2.0-Qwen2VL-2B & 78.9 & 37.1 & 82.7 & 61.0 & 87.8 & 44.3 & 89.1 & 86.3 & 85.6 & 91.1 & 74.4 \\
\tabrowmark{main:one-shot-gme-2b}{b} & gme-Qwen2-VL-2B-Instruct & 82.5 & 55.2 & 90.7 & 92.8 & 93.3 & 70.3 & 98.1 & 92.6 & 97.2 & 98.5 & 87.1 \\
\tabrowmark{main:one-shot-gme-7b}{c} & gme-Qwen2-VL-7B-Instruct & \textbf{87.5} & 56.6 & 92.2 & \textbf{95.6} & 92.7 & 76.6 & \textbf{99.6} & \textbf{95.7} & \textbf{99.5} & \textbf{99.5} & \textbf{89.6} \\
\tabrowmark{main:one-shot-qwen2b}{d} & Qwen3-VL-Embedding-2B & 81.8 & 49.4 & 88.3 & 83.9 & 96.4 & 63.2 & 97.0 & 90.8 & 95.7 & 97.1 & 84.4 \\
\tabrowmark{main:one-shot-qwen8b}{e} & Qwen3-VL-Embedding-8B & 87.0 & 54.0 & 90.9 & 84.1 & \textbf{96.7} & 70.0 & 99.3 & 94.4 & 98.0 & 97.8 & 87.2 \\
\noalign{\vskip 2pt}
\hline
\noalign{\vskip 2pt}
\multicolumn{13}{@{}l@{}}{\textit{One-shot learned sparse retrieval}} \\
\tabrowmark{main:one-shot-vsplade-eff}{f} & V-SPLADE-Efficient (0.25B) & 64.5 & 45.6 & 78.5 & 18.6 & 54.0 & 60.7 & 87.3 & 82.1 & 86.4 & 92.7 & 67.0 \\
\tabrowmark{main:one-shot-vsplade-qua}{g} & V-SPLADE-Quality (0.25B) & 66.9 & 47.3 & 80.0 & 20.8 & 53.1 & 61.5 & 93.9 & 87.3 & 89.1 & 94.8 & 69.5 \\
\noalign{\vskip 2pt}
\hline
\noalign{\vskip 2pt}
\multicolumn{13}{@{}l@{}}{\textit{Piika + V-SPLADE-Efficient}} \\
\tabrowmark{main:gpt-vsplade}{h} & GPT-6.1-Terra & 80.3 & \textbf{56.8} & \textbf{93.8} & 76.9 & 95.8 & \textbf{79.8} & 98.3 & 94.5 & 97.0 & 97.7 & 87.1 \\
\tabrowmark{main:qwen-vsplade}{i} & Qwen3.8-27B & 75.9 & 50.4 & 90.7 & 55.5 & 92.1 & 65.1 & 88.5 & 86.3 & 91.8 & 91.9 & 78.8 \\
\noalign{\vskip 2pt}
\hline
\end{tabular*}

\par\vspace{0.65em}
\caption{nDCG@5 on the ten ViDoRe v1 query sets in MMEB-V2.
\textbf{Avg} denotes the macro-average across all ten sets.
Agent scores are based on the final rankings produced by Piika.
We obtain one-shot dense retrieval scores from the \href{https://huggingface.co/spaces/TIGER-Lab/MMEB-Leaderboard/tree/23bbcbfd673cbeb3ecb3849652bde14b9a8b77db/scores}{MMEB leaderboard} and compute one-shot V-SPLADE scores using our own implementation.}
\label{tab:mmeb-test-ndcg5}
\end{table*}
\section{Experiments}
\subsection{Experimental Setup}
\paragraph{Datasets.}
We evaluate on 16 visual document retrieval sets from MMEB-V2~\cite{vlm2vec}.
These include 10 ViDoRe v1 sets~\cite{colpali}, four ViDoRe v2 sets~\cite{vodorev2}, and two OOD sets, MMLongBench-page~\cite{mmlongbench} and ViDoSeek-page~\cite{vidorag}.
Five sets include non-English queries, namely the two French-language sets in ViDoRe v1 and the three multilingual sets in ViDoRe v2. 
The 16 sets comprise 7,003 test queries and 13,363 positive query--image relevance judgments, with an average of 1.91 relevant images per query.

\paragraph{One-Shot Baselines.}
We use five dense and two learned sparse retrievers as one-shot retrieval baselines. The dense baselines include Qwen3-VL-Embedding~\cite{qwen-vl-embedding} in 2B and 8B variants, GME~\cite{gme} in 2B and 7B variants, and VLM2Vec-V2.0-Qwen2VL-2B~\cite{vlm2vec}. For learned sparse retrieval, we evaluate V-SPLADE-Quality and V-SPLADE-Efficient~\cite{vsplade}.
Both variants share the same 0.25B ModernVBERT~\cite{modernvbert} backbone, with V-SPLADE-Efficient applying stronger sparsity regularization to reduce retrieval costs at the expense of retrieval effectiveness.
Among these dense baselines, gme-Qwen2-VL-7B-Instruct achieves near-SOTA effectiveness on ViDoRe v1, while Qwen3-VL-Embedding-8B achieves near-SOTA effectiveness on ViDoRe v2 and the OOD sets, according to the MMEB-V2 leaderboard.

\paragraph{Implementation Details.}
We evaluate Piika with two VLM backbones, namely GPT-6.1-Terra and Qwen3.8-27B.
We select GPT-6.1-Terra to evaluate Piika with a frontier VLM while keeping inference costs manageable.
We include Qwen3.8-27B to investigate whether the effectiveness gains from agentic search extend to an open-weight VLM.
Although we evaluate both V-SPLADE variants as one-shot baselines, we use only V-SPLADE-Efficient as Piika's retriever because it achieves comparable one-shot retrieval effectiveness to V-SPLADE-Quality at a lower cost~\cite{vsplade}.

\paragraph{Termination Policy.}
Each query has a hard timeout of 300 seconds and an image budget of 100 images, including both search previews and zoom crops.
The harness disables further tool calls and issues a budget warning when 210 seconds have elapsed or when a tool call would exceed the image budget.
The warning prompts the agent to return its final ranking within the remaining time.
If the agent times out without returning a final ranking, we assign the query an nDCG@5 score of zero.
Although we report nDCG@5, we prompt the agent to return a top-30 ranking so that future studies can evaluate larger cutoffs without rerunning the agent.
The exact prompt is provided in Appendix~\ref{app:mmeb-prompts}.

% ViDoRe v2 and page-level OOD
\begin{table*}[!t]
\centering
\footnotesize
\setlength{\tabcolsep}{1.25pt}
\renewcommand{\arraystretch}{1.24}
\vspace{4pt}

\begin{tabular*}{\textwidth}{@{\extracolsep{\fill}}c@{\hspace{0.45em}}l*{5}{c}@{\hspace{0.70em}}*{3}{c}@{}}
\hline
\noalign{\vskip 2pt}
 & & \multicolumn{5}{c}{\textbf{ViDoRe v2}} & \multicolumn{3}{c}{\textbf{OOD (page-level)}} \\
\noalign{\vskip 2pt}
\cline{3-7}\cline{8-10}
\noalign{\vskip 3pt}
 & Method & \shortstack{Biomedical\\lectures} & \shortstack{Economics\\reports} & \shortstack{ESG\\human-labeled} & \shortstack{ESG\\multilingual} & \textbf{Avg} & \shortstack{ViDoSeek-\\page} & \shortstack{MMLong\\Bench-page} & \textbf{Avg} \\
\noalign{\vskip 2pt}
\hline
\noalign{\vskip 2pt}
\multicolumn{10}{@{}l@{}}{\textit{One-shot dense retrieval}} \\
\tabrowmark{main-v2-ood:one-shot-vlm2vec-2b}{a} & VLM2Vec-V2.0-Qwen2VL-2B & 44.6 & 42.3 & 45.8 & 45.7 & 44.6 & 80.3 & 44.7 & 62.5 \\
\tabrowmark{main-v2-ood:one-shot-gme-2b}{b} & gme-Qwen2-VL-2B-Instruct & 54.0 & 50.8 & 60.3 & 50.4 & 53.9 & 79.8 & 51.3 & 65.6 \\
\tabrowmark{main-v2-ood:one-shot-gme-7b}{c} & gme-Qwen2-VL-7B-Instruct & 49.8 & 53.9 & 62.8 & 55.4 & 55.5 & 83.6 & 55.3 & 69.4 \\
\tabrowmark{main-v2-ood:one-shot-qwen2b}{d} & Qwen3-VL-Embedding-2B & 68.2 & 63.1 & 64.6 & 65.5 & 65.3 & 81.9 & 55.7 & 68.8 \\
\tabrowmark{main-v2-ood:one-shot-qwen8b}{e} & Qwen3-VL-Embedding-8B & 71.6 & 67.2 & 71.4 & 69.3 & 69.9 & 88.4 & 60.3 & 74.3 \\
\noalign{\vskip 2pt}
\hline
\noalign{\vskip 2pt}
\multicolumn{10}{@{}l@{}}{\textit{One-shot learned sparse retrieval}} \\
\tabrowmark{main-v2-ood:one-shot-vsplade-eff}{f} & V-SPLADE-Efficient (0.25B) & 23.5 & 21.8 & 42.2 & 24.0 & 27.9 & 72.4 & 44.4 & 58.4 \\
\tabrowmark{main-v2-ood:one-shot-vsplade-qua}{g} & V-SPLADE-Quality (0.25B) & 25.3 & 22.3 & 50.4 & 25.3 & 30.8 & 74.1 & 47.8 & 60.9 \\
\noalign{\vskip 2pt}
\hline
\noalign{\vskip 2pt}
\multicolumn{10}{@{}l@{}}{\textit{Piika + V-SPLADE-Efficient}} \\
\tabrowmark{main-v2-ood:gpt-vsplade}{h} & GPT-6.1-Terra & \textbf{72.5} & \textbf{76.6} & \textbf{82.3} & \textbf{72.1} & \textbf{75.9} & \textbf{95.6} & \textbf{71.7} & \textbf{83.6} \\
\tabrowmark{main-v2-ood:qwen-vsplade}{i} & Qwen3.8-27B & 60.6 & 57.0 & 66.7 & 57.0 & 60.3 & 90.9 & 64.0 & 77.5 \\
\noalign{\vskip 2pt}
\hline
\end{tabular*}

\par\vspace{0.65em}
\caption{nDCG@5 on the four ViDoRe v2 and two page-level OOD query sets in MMEB-V2.
\textbf{Avg} denotes the macro-average within each group.
We obtain the scores as described in Table~\ref{tab:mmeb-test-ndcg5}.}
\label{tab:mmeb-test-ndcg5-2}
\end{table*}

\subsection{Main Results}
Tables~\ref{tab:mmeb-test-ndcg5} and~\ref{tab:mmeb-test-ndcg5-2} compare Piika equipped with V-SPLADE-Efficient against one-shot dense and learned sparse retrievers on 16 visual document retrieval sets from MMEB-V2.
Overall, Piika with GPT-6.1-Terra in row~\tabrow{main:gpt-vsplade} of both tables is competitive with one-shot dense retrievers on ViDoRe v1 and outperforms all five in mean nDCG@5 on both ViDoRe v2 and the OOD sets.
Notably, Piika achieves these results with V-SPLADE-Efficient, a 0.25B learned sparse retriever substantially smaller than the strongest dense baselines.

These results are notable given the substantial effectiveness gap between learned sparse and dense retrievers in the one-shot setting.
Across all three benchmark groups, all five dense retrievers in rows~\tabrow{main:one-shot-vlm2vec-2b}--\tabrow{main:one-shot-qwen8b} achieve higher mean nDCG@5 than either V-SPLADE variant in rows~\tabrow{main:one-shot-vsplade-eff} and~\tabrow{main:one-shot-vsplade-qua}.
Even V-SPLADE-Quality trails the strongest dense baseline by a substantial margin.

On ViDoRe v1, agentic search closes most of this gap.
As shown in Table~\ref{tab:mmeb-test-ndcg5}, Piika with GPT-6.1-Terra in row~\tabrow{main:gpt-vsplade} substantially improves over one-shot V-SPLADE-Efficient in row~\tabrow{main:one-shot-vsplade-eff} and approaches the effectiveness of gme-Qwen2-VL-7B-Instruct~\cite{gme} in row~\tabrow{main:one-shot-gme-7b}.

% In the one-shot setting, however, all five dense retrievers in rows~\tabrow{main:one-shot-vlm2vec-2b}--\tabrow{main:one-shot-qwen8b} achieve higher mean nDCG@5 than either V-SPLADE variant in rows~\tabrow{main:one-shot-vsplade-eff} and~\tabrow{main:one-shot-vsplade-qua} across all three benchmark groups.
% Even V-SPLADE-Quality trails the strongest dense baseline by a substantial margin.
% While a learned sparse retriever may reduce encoding costs and inverted indexing may lower search costs, these potential savings come at the expense of substantially lower one-shot retrieval effectiveness.

% We next evaluate whether a capable search agent can narrow this gap.
% As shown in Table~\ref{tab:mmeb-test-ndcg5}, mean nDCG@5 on ViDoRe v1 rises substantially when moving from one-shot V-SPLADE-Efficient in row~\tabrow{main:one-shot-vsplade-eff} to Piika with GPT-6.1-Terra in row~\tabrow{main:gpt-vsplade}.
% This closes most of the gap with gme-Qwen2-VL-7B-Instruct~\cite{gme} in row~\tabrow{main:one-shot-gme-7b}.

The gap in one-shot retrieval is widest on ViDoRe v2.
Table~\ref{tab:mmeb-test-ndcg5-2} shows that V-SPLADE-Efficient in row~\tabrow{main-v2-ood:one-shot-vsplade-eff} trails Qwen3-VL-Embedding-8B in row~\tabrow{main-v2-ood:one-shot-qwen8b} on all four sets.
Piika with GPT-6.1-Terra in row~\tabrow{main-v2-ood:gpt-vsplade} achieves the highest nDCG@5 on all four sets, surpassing Qwen3-VL-Embedding-8B.
With the open-weight Qwen3.8-27B backbone, Piika in row~\tabrow{main-v2-ood:qwen-vsplade} outperforms the three dense baselines in rows~\tabrow{main-v2-ood:one-shot-vlm2vec-2b}--\tabrow{main-v2-ood:one-shot-gme-7b} in mean nDCG@5 and substantially narrows the gap with Qwen3-VL-Embedding-8B.

On each OOD set in Table~\ref{tab:mmeb-test-ndcg5-2}, Piika outperforms all five dense baselines in rows~\tabrow{main-v2-ood:one-shot-vlm2vec-2b}--\tabrow{main-v2-ood:one-shot-qwen8b} with either backbone.
The margin over Qwen3-VL-Embedding-8B in row~\tabrow{main-v2-ood:one-shot-qwen8b} is larger with GPT-6.1-Terra in row~\tabrow{main-v2-ood:gpt-vsplade} than with Qwen3.8-27B in row~\tabrow{main-v2-ood:qwen-vsplade}.

Overall, these results suggest that learned sparse retrieval with inverted indexes can support effective agentic search over visual documents.
Despite using a substantially smaller learned sparse retriever, Piika with GPT-6.1-Terra remains competitive with strong one-shot dense retrievers on ViDoRe v1 and outperforms them on ViDoRe v2 and the OOD sets.

\subsection{Multilingual Retrieval}

Five of the 16 query sets in Tables~\ref{tab:mmeb-test-ndcg5} and~\ref{tab:mmeb-test-ndcg5-2} include non-English queries.
In ViDoRe v1's Shift Project and TabFQuAD sets, both the queries and the text in the page images are in French~\cite{colpali}.
In ViDoRe v2, the multilingual versions of Biomedical Lectures, Economics Reports, and ESG Reports pair queries in multiple languages with English page images~\cite{vodorev2}.

In one-shot retrieval, both V-SPLADE variants in rows~\tabrow{main:one-shot-vsplade-eff} and~\tabrow{main:one-shot-vsplade-qua} fall furthest behind dense retrieval on these five sets.
For both backbones in rows~\tabrow{main:gpt-vsplade} and~\tabrow{main:qwen-vsplade}, Piika's largest gains over one-shot V-SPLADE-Efficient occur on these same five sets.

As shown in Table~\ref{tab:mmeb-test-ndcg5}, Piika with GPT-6.1-Terra in row~\tabrow{main:gpt-vsplade} substantially narrows the gap between one-shot V-SPLADE-Efficient in row~\tabrow{main:one-shot-vsplade-eff} and the strongest dense baseline on both French-language ViDoRe v1 sets.
On TabFQuAD, Piika nearly matches Qwen3-VL-Embedding-8B in row~\tabrow{main:one-shot-qwen8b}, while on Shift Project, a substantial gap remains with gme-Qwen2-VL-7B-Instruct in row~\tabrow{main:one-shot-gme-7b}.

On each of the three multilingual ViDoRe v2 sets in Table~\ref{tab:mmeb-test-ndcg5-2}, the same agent in row~\tabrow{main-v2-ood:gpt-vsplade} surpasses all five dense baselines in rows~\tabrow{main-v2-ood:one-shot-vlm2vec-2b}--\tabrow{main-v2-ood:one-shot-qwen8b}.

These results suggest that a capable search agent can compensate for V-SPLADE-Efficient's lower one-shot retrieval effectiveness on datasets that include non-English queries.

\subsection{Agent Behavior Analysis}

\begin{table}[t]
\centering
\footnotesize
\setlength{\tabcolsep}{2pt}
\renewcommand{\arraystretch}{1.12}
\begin{tabular*}{\columnwidth}{@{\extracolsep{\fill}}lrr@{}}
\toprule
\textbf{Metric} & \textbf{GPT-6.1-Terra} & \textbf{Qwen3.8-27B} \\
\midrule
\multicolumn{3}{@{}l}{\textit{Retrieval effectiveness}} \\
Previewed recall & 87.1 &  88.2 \\
nDCG@5 & 83.8 & 74.0 \\
\midrule
\multicolumn{3}{@{}l}{\textit{Mean tool calls}} \\
Total tool calls & 8.4 & 11.7 \\
\texttt{search} calls & 8.4 & 10.7 \\
\texttt{zoom} calls & $<0.1$ & 1.0 \\
\midrule
\multicolumn{3}{@{}l}{\textit{Mean pages examined}} \\
Total pages examined & 66.9 & 84.7 \\
Unique pages examined & 32.2 & 38.4 \\
\midrule
\multicolumn{3}{@{}l}{\textit{Mean tokens}} \\
Input & 279,315 & 616,624 \\
Output & 593 & 1,539 \\
Total & 279,908 & 618,163 \\
\bottomrule
\end{tabular*}
\caption{Piika's behavior across 16 visual document retrieval sets from MMEB-V2.}
\label{tab:agent-behavior}
\end{table}
\vspace{-0.1cm}
Table~\ref{tab:agent-behavior} compares Piika's search behavior across the two backbones under the same time and image budgets.
To measure the coverage of relevant images, we define ``previewed recall'' as the fraction of judged relevant page images presented to the agent at least once during search.
The two agents achieve similar previewed recall, with 87.1\% for GPT-6.1-Terra and 88.2\% for Qwen3.8-27B.
Despite its slightly lower recall, GPT-6.1-Terra outperforms Qwen3.8-27B by 9.8 nDCG@5 points.
These results suggest that the two agents differ more in final ranking effectiveness than in their coverage of relevant images.

GPT-6.1-Terra averages 8.4 tool calls per query, compared with 11.7 for Qwen3.8-27B.
Most tool calls are to \texttt{search}, averaging 8.4 and 10.7 per query, respectively.
Both agents rarely invoke \texttt{zoom}, averaging fewer than 0.1 and 1.0 calls per query, respectively.
In text-based Piika, the agent must invoke \texttt{read\_document} to inspect content beyond the retrieved snippets.
In the visual setting, the resized page previews may already retain sufficient visual information for the agents to assess relevance, reducing the need for further inspection.

To further understand how the two agents explore the corpus, we report two metrics.
In Table~\ref{tab:agent-behavior}, ``Total pages examined'' counts all page images presented to the agent during search, including repeated views, while ``Unique pages examined'' counts each distinct page only once.
Both metrics are averaged over queries.
GPT-6.1-Terra examines 66.9 pages per query on average, compared with 84.7 for Qwen3.8-27B.
When counting only distinct pages, the gap narrows from 17.8 to 6.2, with averages of 32.2 and 38.4, respectively.
Although Piika makes more \texttt{search} calls and examines more pages per query with Qwen3.8-27B than with GPT-6.1-Terra, the difference in the number of distinct pages examined is relatively small.

GPT-6.1-Terra also consumes substantially fewer tokens, averaging 279,315 input tokens and 593 output tokens per query, compared with 616,624 and 1,539 for Qwen3.8-27B.
Overall, GPT-6.1-Terra achieves higher retrieval effectiveness with fewer tool calls and less than half the total token consumption of Qwen3.8-27B.

\section{Conclusion}

\textit{Is learned sparse retrieval with inverted indexes sufficient for agentic search over visual documents?}
Based on our experiments across 16 query sets from MMEB-V2, our answer is yes.
On ViDoRe v1, Piika with GPT-6.1-Terra narrows the gap between one-shot V-SPLADE-Efficient and the strongest dense baseline from 22.6 to 2.5 nDCG@5 points.
The same agent outperforms all one-shot dense baselines on each of the four ViDoRe v2 sets and both OOD sets. With the open-weight Qwen3.8-27B, Piika outperforms three dense baselines on average across ViDoRe v2 and all five on each OOD set.

Piika achieves its largest gains with both backbones on the five sets containing non-English queries, where the gap between one-shot sparse and dense retrieval is widest.
Across these sets, Piika improves mean nDCG@5 over one-shot V-SPLADE-Efficient by 50.4 points with GPT-6.1-Terra and 36.1 points with Qwen3.8-27B.

The two backbones achieve similar previewed recall. 
With GPT-6.1-Terra, Piika scores 9.8 nDCG@5 points higher on average than with Qwen3.8-27B while using fewer successful tool calls and less than half as many tokens per query.

Our central claim is not that learned sparse retrieval universally outperforms dense retrieval in agentic search, but that a capable agentic loop can mitigate the effectiveness gap observed in one-shot retrieval.
These findings prompt us to reconsider whether effective agentic search over visual documents requires the additional memory and storage associated with dense indexing.
% \section*{Limitations}

% Enable for the final version if needed.
% \section*{Acknowledgments}
\section*{Acknowledgments}
This research was supported in part by the Natural Sciences and Engineering Research Council (NSERC) of Canada.

% Add entries to custom.bib, then uncomment after adding citations.
\bibliography{custom}

@article{
vlm2vec,
title={{VLM2Vec-V2}: Advancing Multimodal Embedding for Videos, Images, and Visual Documents},
author={Rui Meng and Ziyan Jiang and Ye Liu and Mingyi Su and Xinyi Yang and Yuepeng Fu and Can Qin and Raghuveer Thirukovalluru and Xuan Zhang and Zeyuan Chen and Ran Xu and Caiming Xiong and Yingbo Zhou and Wenhu Chen and Semih Yavuz},
journal={Transactions on Machine Learning Research},
issn={2835-8856},
year={2026},
url={https://openreview.net/forum?id=TpU38jbKIJ}
}

@inproceedings{vidorag,
    title = "{V}i{D}o{RAG}: Visual Document Retrieval-Augmented Generation via Dynamic Iterative Reasoning Agents",
    author = "Wang, Qiuchen  and
      Ding, Ruixue  and
      Chen, Zehui  and
      Wu, Weiqi  and
      Wang, Shihang  and
      Xie, Pengjun  and
      Zhao, Feng",
    editor = "Christodoulopoulos, Christos  and
      Chakraborty, Tanmoy  and
      Rose, Carolyn  and
      Peng, Violet",
    booktitle = "Proceedings of the 2025 Conference on Empirical Methods in Natural Language Processing",
    month = nov,
    year = "2025",
    address = "Suzhou, China",
    publisher = "Association for Computational Linguistics",
    url = "https://aclanthology.org/2025.emnlp-main.464/",
    doi = "10.18653/v1/2025.emnlp-main.464",
    pages = "9113--9134",
    ISBN = "979-8-89176-332-6"
}

@inproceedings{piika,
    title = "Rethinking Agentic Search with {Piika}: Is Lexical Retrieval Sufficient?",
    author = "Hsu, Tz-Huan  and
      Yang, Jheng-Hong  and
      Ge, Yijun  and
      Lin, Jimmy",
    editor = "Kamalloo, Ehsan  and
      Gontier, Nicolas  and
      Rozanov, Nikolai  and
      Hashemzadeh, Maryam  and
      Arora, Akhil",
    booktitle = "Proceedings of the Second Workshop for {RE}search on Agent Language Models ({REALM} 2026)",
    month = oct,
    year = "2026",
    address = "Budapest, Hungary",
    publisher = "Association for Computational Linguistics",
    url = "https://aclanthology.org/2026.realm-1.104/",
    doi = "10.18653/2026.realm-1.104",
    pages = "1534--1550",
    ISBN = "979-8-89176-485-9"
}

@article{hnsw,
author = {Malkov, Yu A. and Yashunin, D. A.},
title = {Efficient and Robust Approximate Nearest Neighbor Search Using Hierarchical Navigable Small World Graphs},
year = {2020},
issue_date = {April 2020},
publisher = {IEEE Computer Society},
address = {USA},
volume = {42},
number = {4},
issn = {0162-8828},
url = {https://doi.org/10.1109/TPAMI.2018.2889473},
doi = {10.1109/TPAMI.2018.2889473},
journal = {IEEE Trans. Pattern Anal. Mach. Intell.},
month = apr,
pages = {824--836},
numpages = {13}
}

@inproceedings{vsplade,
  author = {Gyu-Hwung Cho and Youngjune Lee and Kiyoon Jeong and Siyoung Lee and Sanggyu Han and Hervé Déjean and Stéphane Clinchant and Hwang, {Seung-won}},
  title = {Inference-Free Multimodal Learned Sparse Retrieval for Production-Scale Visual Document Search},
  booktitle = {Proceedings of the 35th ACM International Conference on Information and Knowledge Management},
  year = {2026},
  publisher = {Association for Computing Machinery},
  pages = {783--794},
  doi = {10.1145/3799682.3840581},
  url = {https://doi.org/10.1145/3799682.3840581},
}

@inproceedings{mmlsr,
  author = {Thong Nguyen and Mariya Hendriksen and Andrew Yates and Maarten de Rijke},
  title = {Multimodal Learned Sparse Retrieval with Probabilistic Expansion Control},
  booktitle = {Advances in Information Retrieval: 46th European Conference on Information Retrieval (ECIR 2024), Part II},
  year = {2024},
  series = {Lecture Notes in Computer Science},
  volume = {14609},
  publisher = {Springer Nature Switzerland},
  pages = {448--464},
  doi = {10.1007/978-3-031-56060-6_29},
  url = {https://doi.org/10.1007/978-3-031-56060-6_29},
}

@inproceedings{pyserini,
author = {Lin, Jimmy and Ma, Xueguang and Lin, Sheng-Chieh and Yang, Jheng-Hong and Pradeep, Ronak and Nogueira, Rodrigo},
title = {{Pyserini}: A {Python} Toolkit for Reproducible Information Retrieval Research with Sparse and Dense Representations},
year = {2021},
isbn = {9781450380379},
publisher = {Association for Computing Machinery},
address = {New York, NY, USA},
url = {https://doi.org/10.1145/3404835.3463238},
doi = {10.1145/3404835.3463238},
booktitle = {Proceedings of the 44th International ACM SIGIR Conference on Research and Development in Information Retrieval},
pages = {2356--2362},
numpages = {7},
location = {Virtual Event, Canada},
series = {SIGIR '21}
}

@inproceedings{rag,
author = {Lewis, Patrick and Perez, Ethan and Piktus, Aleksandra and Petroni, Fabio and Karpukhin, Vladimir and Goyal, Naman and K{\"u}ttler, Heinrich and Lewis, Mike and Yih, Wen-tau and Rockt{\"a}schel, Tim and Riedel, Sebastian and Kiela, Douwe},
title = {Retrieval-augmented generation for knowledge-intensive {NLP} tasks},
year = {2020},
publisher = {Curran Associates, Inc.},
booktitle = {Advances in Neural Information Processing Systems},
volume = {33},
pages = {9459--9474},
url = {https://proceedings.neurips.cc/paper/2020/hash/6b493230205f780e1bc26945df7481e5-Abstract.html}
}

@inproceedings{react,
  title = {{ReAct}: Synergizing Reasoning and Acting in Language Models},
  author = {Yao, Shunyu and Zhao, Jeffrey and Yu, Dian and Du, Nan and Shafran, Izhak and Narasimhan, Karthik and Cao, Yuan},
  booktitle = {The Eleventh International Conference on Learning Representations},
  year = {2023},
  url = {https://openreview.net/forum?id=WE_vluYUL-X},
}

@inproceedings{dci,
  author = {Zhuofeng Li and Haoxiang Zhang and Cong Wei and Pan Lu and Ping Nie and Yi Lu and Yuyang Bai and Shangbin Feng and Hangxiao Zhu and Ming Zhong and Yuyu Zhang and Jianwen Xie and Yejin Choi and James Zou and Jiawei Han and Wenhu Chen and Jimmy Lin and Dongfu Jiang and Yu Zhang},
  title = {Beyond Semantic Similarity: Rethinking Retrieval for Agentic Search via Direct Corpus Interaction},
  booktitle = {Advances in Neural Information Processing Systems},
  year = {2026},
  url = {https://neurips.cc/virtual/2026/loc/atlanta/poster/155649},
}

@misc{drdci,
      title={{Dr-DCI}: Scaling Direct Corpus Interaction via Dynamic Workspace Expansion}, 
      author={Yi Lu and Zhuofeng Li and Ping Nie and Haoxiang Zhang and Yuyu Zhang and Kai Zou and Wenhu Chen and Jimmy Lin and Dongfu Jiang and Yu Zhang},
      year={2026},
      eprint={2606.14885},
      archivePrefix={arXiv},
      primaryClass={cs.AI},
      url={https://arxiv.org/abs/2606.14885}, 
}

@inproceedings{
agentir,
title={Agent{IR}: Reasoning-Aware Retrieval for Deep Research Agents},
author={Zijian Chen and Xueguang Ma and Shengyao Zhuang and Jimmy Lin and Akari Asai and Victor Zhong},
booktitle={Third Conference on Language Modeling},
year={2026},
url={https://openreview.net/forum?id=rn8kjxilhF}
}

@inproceedings{splade,
author = {Formal, Thibault and Piwowarski, Benjamin and Clinchant, St{\'e}phane},
title = {{SPLADE}: Sparse Lexical and Expansion Model for First Stage Ranking},
year = {2021},
isbn = {9781450380379},
publisher = {Association for Computing Machinery},
address = {New York, NY, USA},
url = {https://doi.org/10.1145/3404835.3463098},
doi = {10.1145/3404835.3463098},
booktitle = {Proceedings of the 44th International ACM SIGIR Conference on Research and Development in Information Retrieval},
pages = {2288--2292},
numpages = {5},
location = {Virtual Event, Canada},
series = {SIGIR '21}
}

@inproceedings{colpali,
  author = {Manuel Faysse and Hugues Sibille and Tony Wu and Bilel Omrani and Gautier Viaud and Céline Hudelot and Pierre Colombo},
  title = {{ColPali}: Efficient Document Retrieval with Vision Language Models},
  booktitle = {The Thirteenth International Conference on Learning Representations},
  year = {2025},
  url = {https://proceedings.iclr.cc/paper_files/paper/2025/hash/99e9e141aafc314f76b0ca3dd66898b3-Abstract-Conference.html},
}

@inproceedings{mmlongbench,
  author = {Yubo Ma and Yuhang Zang and Liangyu Chen and Meiqi Chen and Yizhu Jiao and Xinze Li and Xinyuan Lu and Ziyu Liu and Yan Ma and Xiaoyi Dong and Pan Zhang and Liangming Pan and Yu-Gang Jiang and Jiaqi Wang and Yixin Cao and Aixin Sun},
  title = {{MMLongBench-Doc}: Benchmarking Long-Context Document Understanding with Visualizations},
  booktitle = {Advances in Neural Information Processing Systems},
  year = {2024},
  volume = {37},
  publisher = {Curran Associates, Inc.},
  pages = {95963--96010},
  doi = {10.52202/079017-3041},
  url = {https://proceedings.neurips.cc/paper_files/paper/2024/hash/ae0e43289bffea0c1fa34633fc608e92-Abstract-Datasets_and_Benchmarks_Track.html},
}

@misc{vodorev2,
      title={{ViDoRe} Benchmark {V2}: Raising the Bar for Visual Retrieval}, 
      author={Quentin Macé and António Loison and Manuel Faysse},
      year={2025},
      eprint={2505.17166},
      archivePrefix={arXiv},
      primaryClass={cs.IR},
      url={https://arxiv.org/abs/2505.17166}, 
}

@inproceedings{mmebed,
  author = {Sheng-Chieh Lin and Chankyu Lee and Mohammad Shoeybi and Jimmy Lin and Bryan Catanzaro and Wei Ping},
  title = {{MM-Embed}: Universal Multimodal Retrieval with Multimodal {LLMs}},
  booktitle = {The Thirteenth International Conference on Learning Representations},
  year = {2025},
  url = {https://proceedings.iclr.cc/paper_files/paper/2025/hash/6d5d6afa9957cfc9142ba60e78a467e9-Abstract-Conference.html},
}

@inproceedings{dse,
    title = "Unifying Multimodal Retrieval via Document Screenshot Embedding",
    author = "Ma, Xueguang  and
      Lin, Sheng-Chieh  and
      Li, Minghan  and
      Chen, Wenhu  and
      Lin, Jimmy",
    editor = "Al-Onaizan, Yaser  and
      Bansal, Mohit  and
      Chen, Yun-Nung",
    booktitle = "Proceedings of the 2024 Conference on Empirical Methods in Natural Language Processing",
    month = nov,
    year = "2024",
    address = "Miami, Florida, USA",
    publisher = "Association for Computational Linguistics",
    url = "https://aclanthology.org/2024.emnlp-main.373/",
    doi = "10.18653/v1/2024.emnlp-main.373",
    pages = "6492--6505"
}

@inproceedings{operational-advice,
    title = "Operational Advice for Dense and Sparse Retrievers: {HNSW}, Flat, or Inverted Indexes?",
    author = "Lin, Jimmy",
    editor = "Rehm, Georg  and
      Li, Yunyao",
    booktitle = "Proceedings of the 63rd Annual Meeting of the {A}ssociation for {C}omputational {L}inguistics (Volume 6: Industry Track)",
    month = jul,
    year = "2025",
    address = "Vienna, Austria",
    publisher = "Association for Computational Linguistics",
    url = "https://aclanthology.org/2025.acl-industry.61/",
    doi = "10.18653/v1/2025.acl-industry.61",
    pages = "865--872",
    ISBN = "979-8-89176-288-6"
}

@inproceedings {gme,
author = { Zhang, Xin and Zhang, Yanzhao and Xie, Wen and Li, Mingxin and Dai, Ziqi and Long, Dingkun and Xie, Pengjun and Zhang, Meishan and Li, Wenjie and Zhang, Min },
booktitle = { 2025 IEEE/CVF Conference on Computer Vision and Pattern Recognition (CVPR) },
title = {Bridging Modalities: Improving Universal Multimodal Retrieval by Multimodal Large Language Models},
year = {2025},
pages = {9274--9285},
doi = {10.1109/CVPR52734.2025.00866},
url = {https://doi.org/10.1109/CVPR52734.2025.00866},
publisher = {IEEE Computer Society},
address = {Los Alamitos, CA, USA},
month =Jun}

@inproceedings{dense,
    title = "Dense Passage Retrieval for Open-Domain Question Answering",
    author = "Karpukhin, Vladimir  and
      Oguz, Barlas  and
      Min, Sewon  and
      Lewis, Patrick  and
      Wu, Ledell  and
      Edunov, Sergey  and
      Chen, Danqi  and
      Yih, Wen-tau",
    editor = "Webber, Bonnie  and
      Cohn, Trevor  and
      He, Yulan  and
      Liu, Yang",
    booktitle = "Proceedings of the 2020 Conference on Empirical Methods in Natural Language Processing",
    month = nov,
    year = "2020",
    address = "Online",
    publisher = "Association for Computational Linguistics",
    url = "https://aclanthology.org/2020.emnlp-main.550/",
    doi = "10.18653/v1/2020.emnlp-main.550",
    pages = "6769--6781"
}

@misc{sparseup,
      title={{SPARSEUP}: Towards Better Recipes for Training Modern Learned Sparse Retrievers}, 
      author={Thibault Formal and Pierre Erbacher and Cosimo Rulli and Paulo Roberto Moura Junior},
      year={2026},
      eprint={2611.09680},
      archivePrefix={arXiv},
      primaryClass={cs.IR},
      url={https://arxiv.org/abs/2611.09680}, 
}

@inproceedings{search-o1,
    title = "{S}earch-o1: Agentic Search-Enhanced Large Reasoning Models",
    author = "Li, Xiaoxi  and
      Dong, Guanting  and
      Jin, Jiajie  and
      Zhang, Yuyao  and
      Zhou, Yujia  and
      Zhu, Yutao  and
      Zhang, Peitian  and
      Dou, Zhicheng",
    editor = "Christodoulopoulos, Christos  and
      Chakraborty, Tanmoy  and
      Rose, Carolyn  and
      Peng, Violet",
    booktitle = "Proceedings of the 2025 Conference on Empirical Methods in Natural Language Processing",
    month = nov,
    year = "2025",
    address = "Suzhou, China",
    publisher = "Association for Computational Linguistics",
    url = "https://aclanthology.org/2025.emnlp-main.276/",
    doi = "10.18653/v1/2025.emnlp-main.276",
    pages = "5420--5438",
    ISBN = "979-8-89176-332-6"
}

@inproceedings{
search-r1,
title={{Search-R1}: Training {LLMs} to Reason and Leverage Search Engines with Reinforcement Learning},
author={Bowen Jin and Hansi Zeng and Zhenrui Yue and Jinsung Yoon and Sercan {\"O}. Ar{\i}k and Dong Wang and Hamed Zamani and Jiawei Han},
booktitle={Second Conference on Language Modeling},
year={2025},
url={https://openreview.net/forum?id=Rwhi91ideu}
}

@article{bm25,
author = {Robertson, Stephen and Zaragoza, Hugo},
title = {The Probabilistic Relevance Framework: {BM25} and Beyond},
year = {2009},
publisher = {Now Publishers Inc.},
address = {Hanover, MA, USA},
volume = {3},
number = {4},
issn = {1554-0669},
url = {https://doi.org/10.1561/1500000019},
doi = {10.1561/1500000019},
journal = {Found. Trends Inf. Retr.},
pages = {333--389},
numpages = {57}
}

@misc{qwen-embedding,
      title={{Qwen3 Embedding}: Advancing Text Embedding and Reranking Through Foundation Models}, 
      author={Yanzhao Zhang and Mingxin Li and Dingkun Long and Xin Zhang and Huan Lin and Baosong Yang and Pengjun Xie and An Yang and Dayiheng Liu and Junyang Lin and Fei Huang and Jingren Zhou},
      year={2025},
      eprint={2506.05176},
      archivePrefix={arXiv},
      primaryClass={cs.CL},
      url={https://arxiv.org/abs/2506.05176}, 
}

@misc{qwen-vl-embedding,
  author = {Mingxin Li and Yanzhao Zhang and Dingkun Long and Keqin Chen and Sibo Song and Shuai Bai and Zhibo Yang and Pengjun Xie and An Yang and Dayiheng Liu and Jingren Zhou and Junyang Lin},
  title = {{Qwen3-VL-Embedding} and {Qwen3-VL-Reranker}: A Unified Framework for State-of-the-Art Multimodal Retrieval and Ranking},
  year = {2026},
  eprint = {2601.04720},
  archivePrefix = {arXiv},
  primaryClass = {cs.CL},
  url = {https://arxiv.org/abs/2601.04720},
}

@inproceedings{reflect-and-retrieve,
    title = "Reflect and Retrieve: Multimodal Agentic Retrieval with Reflection and Query Agents for Document Search",
    author = "Gangopadhyay, Tryambak  and
      Salekin, Md Sirajus  and
      Qian, Yiyue  and
      Agu, Nkechinyere Nneka  and
      Zhang, Shinan  and
      Han, Rinne",
    editor = "T.Y.S.S., Santosh  and
      Agarwal, Amit  and
      Gupta, Vivek  and
      Kementchedjhieva, Yova  and
      Garimella, Aparna  and
      Hou, Yufang",
    booktitle = "The Proceedings of Workshop on Document Intelligence and Understanding",
    month = oct,
    year = "2026",
    address = "Budapest, Hungary",
    publisher = "Association for Computational Linguistics",
    url = "https://aclanthology.org/2026.docinsights-1.10/",
    doi = "10.18653/2026.docinsights-1.10",
    pages = "138--154",
    ISBN = "979-8-89176-477-4"
}

@inproceedings{colbertv2,
    title = "{C}ol{BERT}v2: Effective and Efficient Retrieval via Lightweight Late Interaction",
    author = "Santhanam, Keshav  and
      Khattab, Omar  and
      Saad-Falcon, Jon  and
      Potts, Christopher  and
      Zaharia, Matei",
    editor = "Carpuat, Marine  and
      de Marneffe, Marie-Catherine  and
      Meza Ruiz, Ivan Vladimir",
    booktitle = "Proceedings of the 2022 Conference of the {N}orth {A}merican Chapter of the {A}ssociation for {C}omputational {L}inguistics: Human Language Technologies",
    month = jul,
    year = "2022",
    address = "Seattle, United States",
    publisher = "Association for Computational Linguistics",
    url = "https://aclanthology.org/2022.naacl-main.272/",
    doi = "10.18653/v1/2022.naacl-main.272",
    pages = "3715--3734"
}

@misc{wacky-weights-learned-sparse,
      title={Wacky Weights in Learned Sparse Representations and the Revenge of Score-at-a-Time Query Evaluation}, 
      author={Joel Mackenzie and Andrew Trotman and Jimmy Lin},
      year={2021},
      eprint={2110.11540},
      archivePrefix={arXiv},
      primaryClass={cs.IR},
      url={https://arxiv.org/abs/2110.11540}, 
}

@InProceedings{modernvbert,
  title = 	 {{M}odern{VBERT}: Towards Smaller Visual Document Retrievers},
  author =       {Teiletche, Paul and Mac\'{e}, Quentin and Conti, Max and Loison, Ant\'{o}nio and Viaud, Gautier and Colombo, Pierre and Faysse, Manuel},
  booktitle = 	 {Proceedings of the 43rd International Conference on Machine Learning},
  pages = 	 {119924--119950},
  year = 	 {2026},
  editor = 	 {Zhang, Tong and Dudik, Miroslav and Jaggi, Martin and Agarwal, Alekh and Li, Sharon and Schuurmans, Dale and Zhu, Jerry and Berkenkamp, Felix and Dong, Hanze and Bietti, Alberto},
  volume = 	 {306},
  series = 	 {Proceedings of Machine Learning Research},
  month = 	 {06--11 Jul},
  publisher =    {PMLR},
  url = 	 {https://proceedings.mlr.press/v306/teiletche26a.html}
}

\appendix
\onecolumn
\section{Prompts}
\label{app:mmeb-prompts}

\begingroup
\newcommand{\MMPItem}[2]{\par\noindent\hangindent=1.5em\hangafter=1\makebox[1.5em][l]{#1}#2\par}
\newcommand{\MMPFormat}{\par\noindent Ranked List:\\
1. \{docid\}\\
2. \{docid\}\\
3. \{docid\}\par}
\setlength{\parindent}{0pt}
\setlength{\parskip}{.28\baselineskip}
\tcbset{mmeb prompt/.style={breakable,boxrule=.35pt,arc=1.5mm,
  left=2mm,right=2mm,top=1.5mm,bottom=1.5mm,fontupper=\footnotesize,fonttitle=\sffamily\bfseries,
  before skip=8pt,after skip=8pt}}
\begin{tcolorbox}[mmeb prompt,title={Initial Retrieval Prompt},colback=blue!3!white,colframe=blue!35!black]
You are a research and retrieval agent using only the provided tools.\par
\noindent Workflow:\par\nopagebreak
\MMPItem{1.}{Use search with a concise raw query string based on the original question.}
\MMPItem{2.}{Prefer short lexical searches over long natural-language rewrites.}
\MMPItem{3.}{Inspect the ranked hits returned directly by search before rewriting the query.}
\MMPItem{4.}{If a promising image contains a detail you need to verify, use zoom to inspect it (for example, an axis label, legend, or symbol).}
\MMPItem{5.}{Pass the docid and a bbox in search-preview pixels, using the width and height reported by search. Zoom maps it to the original image; do not scale the coordinates yourself or use pixels from a zoom crop.}
\MMPItem{6.}{Every call to search and zoom must include reason as the first argument. Keep it specific, under 100 words, and focused on the clue, gap, candidate, or ranking issue.}
\MMPItem{7.}{Satisfy every requested output below; use the same research pass for all outputs.}
\MMPItem{8.}{As soon as you have enough evidence and candidates, stop using tools and answer in plain assistant text.}
\noindent Ranked-list output:\par\nopagebreak
\MMPItem{-}{Return exactly 30 unique document ids. Continue searching until you have at least 30 plausible candidates; do not return fewer than 30.}
\MMPItem{-}{Deduplicate document ids and rank them by estimated relevance, most relevant first.}
\MMPItem{-}{Do not include scores, titles, snippets, citations, or explanations within the ranked list.}
Your final response must contain exactly these sections in this order:\par
\MMPFormat
Do not include any text before, after, or between those sections beyond the requested fields and ranked document lines.\par
If you later receive a user steer telling you to submit now, stop using tools immediately and answer right away with the exact final response format below. Do not do more research after that steer.\par
Question: \{query\}\par

\end{tcolorbox}

\newcommand{\MMPSubmitWarning}{%
Stop using tools immediately and submit your final response right now using only the evidence and candidates already available.\par
The requested ranked list contains exactly 30 unique document ids (maximum depth 30). If you have fewer available candidates, submit those now; do not invent docids or resume retrieval to meet the count.\par
Deduplicate document ids and rank them by estimated relevance, most relevant first.\par
Do not include scores, titles, snippets, citations, or explanations within the ranked list.\par
Your final response must contain exactly these sections in this order:\par
\MMPFormat
Do not include any text beyond the requested fields and ranked document lines.\par}

\begin{tcolorbox}[mmeb prompt,title={Time Budget Warning},colback=blue!6!white,colframe=blue!40!black]
Time budget is nearly exhausted.\par
Further retrieval is now blocked to preserve time for submission.\par
\MMPSubmitWarning
\end{tcolorbox}

\begin{tcolorbox}[mmeb prompt,title={Image Budget Warning},colback=blue!6!white,colframe=blue!40!black]
Image budget reached: this request would exceed the limit of 100 search and zoom images.\par
Further search and zoom are blocked. Previously returned images and evidence are still available.\par
\MMPSubmitWarning
\end{tcolorbox}
\endgroup

% \section{Additional Details}

\end{document}